\documentclass[aip,jcp,reprint,longbibliography,noeprint,citeautoscript]{revtex4-1}

\DeclareMathAlphabet{\mathcal}{OMS}{cmsy}{m}{n}

\usepackage{graphicx}
\usepackage{dcolumn}
\usepackage{amsmath,amsfonts,amsthm,bm}
\usepackage{blkarray}

\usepackage[utf8]{inputenc}
\usepackage[T1]{fontenc}
\usepackage{mathptmx}
\usepackage{etoolbox}
\usepackage{braket}
\usepackage{babel}
\usepackage{xcolor}
\usepackage{booktabs}
\usepackage{siunitx}
\usepackage{hyperref}

\makeatletter
\def\@email#1#2{%
	\endgroup
	\patchcmd{\titleblock@produce}
	{\frontmatter@RRAPformat}
	{\frontmatter@RRAPformat{\produce@RRAP{*#1\href{mailto:#2}{#2}}}\frontmatter@RRAPformat}
	{}{}
}%
\makeatother

\begin{document}

\title{Mixed quantum--classical simulations of charge and energy transfer in a singlet fission--active donor--acceptor complex using anharmonic vibronic coupling models}

\author{Karin S. Thalmann}
\email[]{karin.thalmann@physik.uni-freiburg.de}
\affiliation{Institute of Physics, University of Freiburg, Hermann-Herder-Str. 3, 79104 Freiburg, Germany.}

\author{Johan E. Runeson}
\affiliation{Institute of Physics, University of Freiburg, Hermann-Herder-Str. 3, 79104 Freiburg, Germany.}

\author{Pedro B. Coto}
\affiliation{Nanomaterials and Nanotechnology Research Center (CINN), CSIC-University of Oviedo-Principality of Asturias and Donostia International Physics Center (DIPC), Avda. de la Vega 4--6, 33940 El Entrego, Spain.}

\author{Michael Thoss}
\affiliation{Institute of Physics, University of Freiburg, Hermann-Herder-Str. 3, 79104 Freiburg, Germany.}

\begin{abstract}
	Singlet fission is a photophysical process converting an excited singlet state to two triplet states that could be utilized to enhance the efficiency of solar cells beyond the Shockley--Queisser limit. In our previous work~[J. Chem. Theory Comput. \textbf{22}, 2129 (2026)], we analyzed singlet fission as well as charge and energy transfer processes in two linked diazadiborine chromophore units combined with tetracyanoquinodimethane using \textit{ab initio} multireference perturbation theory and quantum dynamical simulations based on a linear vibronic coupling model Hamiltonian. Here, we extend this model to include anharmonic and higher-order terms and examine their impact on the dynamics. In a reduced model, incorporating an anharmonic potential enhances charge and energy transfer to the acceptor. Furthermore, mixed quantum--classical surface-hopping simulations qualitatively reproduce the quantum results and enable dynamical calculations on non-linear coupling Hamiltonians with more vibrational modes than is tractable with exact quantum methods. Our results show that anharmonicity has a negligible effect on the full system, whereas quadratic terms slightly enhance intramolecular singlet fission as well as charge and energy transfer without changing the underlying mechanisms. Overall, the results validate the use of the linear vibronic coupling model and of surface hopping simulations as efficient tools to analyze complex singlet fission--active systems.
\end{abstract}

\maketitle

\section{Introduction}

Singlet fission (SF) is a photophysical spin-allowed process in organic molecules transforming an excited singlet state to two triplet states mediated by a multiexcitonic triplet-pair state~\cite{smith2010singlet,berkelbach2013microscopic,smith2013recent,casanova2018theoretical}. Since materials exhibiting singlet fission can generate two charge carriers per photon instead of one, they are highly relevant for photovoltaic applications~\cite{rao2017harnessing,xia2017singleta,ito2018moleculara,nakamura2019quantitative,daiber2021realistic,baldacchino2022singlet}. To harvest the charge and/or energy, an electron acceptor can be added to a SF-active molecule~\cite{pun2017triplet,willems2019effect,liu2022effects,aboutaka2023groundstate}. After photon absorption and SF, the charge carriers or the energy are transferred to the acceptor molecule. To increase the efficiency of these processes, loss decay channels to energetically low-lying states in the acceptor should be prevented, which could be achieved through the rational design of the molecular systems and the control of their energies and vibronic couplings. Previous studies~\cite{mies1964effects,hart2018femtosecond,schweicher2019chasing,alvertis2022importance} have shown that anharmonic vibrational effects in molecules can have a strong impact on energy and charge transfer efficiency. Not only anharmonicity, but also quadratic coupling correcting the vibrational mode frequencies can influence the photoinduced dynamics. These two aspects are neglected in conventional linear vibronic coupling models, and it remains unclear to what extent they are important to describe SF-induced charge and energy transfer processes.

\begin{figure}
	\centering
	\includegraphics[width=0.9\linewidth]{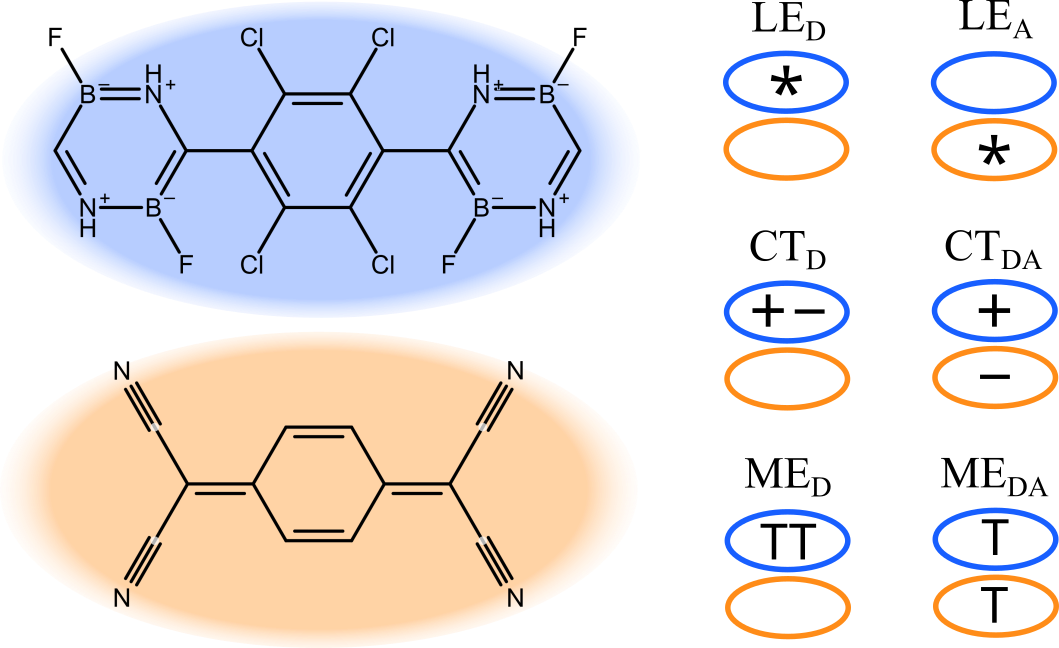}
	\caption{\label{fig:struc} Left: Molecular system consisting of a DADB donor (blue) and TCNQ acceptor (orange). Right: Schematic classification of the diabatic electronic states. The blue and orange ellipses denote the donor and acceptor molecule, respectively, while the $*$ describes an excitation, the $+$ a cation, the $-$ an anion, and T a triplet or multiexcitonic character.}
\end{figure}
In our previous work,\cite{thalmann2026unraveling} we investigated SF, charge and energy transfer processes in a donor--acceptor complex consisting of  a SF-active bis(diazadiborine)-based chromophore (DADB)~\cite{zeng2016throughlinkera} donor molecule and a tetracyanoquinodimethane (TCNQ) acceptor (see~\autoref{fig:struc}). Using  quantum dynamical simulations based on a linear vibronic coupling model, we revealed the existence of a complex interplay between SF, charge transfer, and energy transfer processes, identifying three competing processes involving the donor and the acceptor: (i) intermolecular SF, (ii) intramolecular SF followed by charge and energy transfer, and (iii) energy-loss decay channels toward low-lying electronic states.  In process (i), the complex is excited to a locally excited donor state LE$_\mathrm{D}$, after which it undergoes an intermolecular SF process to the multiexcitonic state ME$_\mathrm{DA}$ mediated by the intermolecular charge transfer states CT$_\mathrm{DA}$. In process (ii), intramolecular SF from the LE$_\mathrm{D}$ to a multiexcitonic state in the donor, ME$_\mathrm{D}$, occurs directly or mediated over intramolecular charge transfer states CT$_\mathrm{D}$, followed by a charge and energy transfer to the ME$_\mathrm{DA}$ or to energetically high-lying CT$_\mathrm{DA}$ states. Process (iii) involves charge or energy transfer to the locally excited acceptor state LE$_\mathrm{A}$ and to energetically low-lying CT$_\mathrm{DA}$ states (and thereby inhibits singlet fission). Furthermore, we demonstrated the instrumental role that molecular vibrations play in these processes. Specifically, we showed that the ring-breathing vibrational modes in the tetrachlorophenylene bridge of the donor molecule is crucial for driving these charge and energy transfer mechanisms in the complex. 

In the present article, we extend the description of the trigonal ring-breathing modes in the DADB-TCNQ donor--acceptor complex by including anharmonic terms. In addition, the vibronic coupling of the modes are expanded to quadratic order to describe the frequency shifts of the potential energy surfaces. The couplings are obtained from fits to high-level \textit{ab initio} multireference perturbation theory methods. Using this refined model, we assess the suitability of the linear vibronic coupling model for the system and investigate the role of anharmonicity as well as quadratic couplings on SF, charge transfer and energy transfer processes. Unlike the previous linear vibronic coupling model, it is not tractable to simulate the refined non-linear vibronic coupling model with high-level quantum dynamics. Previous work~\cite{tao2014electronically,zheng2016ultrafast,casanova2018theoretical,smorka2026mixed} employed mixed quantum--classical simulations in the context of SF and compared it to exact quantum dynamical simulations. Their comparison found that the multi-state mapping approach to surface hopping (MASH)\cite{runeson2023multistate} lead to better agreement than Ehrenfest dynamics or spin-mapping dynamics~\cite{smorka2026mixed}. Here, we employ MASH, as well as the more conventional fewest-switches surface hopping (FSSH) method~\cite{tully1990moleculara}. Both methods are first benchmarked against linear and reduced anharmonic coupling models, and subsequently applied to the full non-linear coupling models. The model and simulation details are presented in section II, the results in section III, and conclusions in section IV.
\section{Theory}

The general vibronic coupling model is described by the Hamiltonian (with $\hbar = 1$ throughout)
\begin{equation}\label{eq:H_full}
    \begin{split}
        \mathcal{H} &= \sum_I H_{II} \ket{I}\bra{I} + \sum_{I>J} (V_{IJ}\ket{I}\bra{J}+h.c.)
    \end{split}
\end{equation}
where $\ket{I}$ and $\ket{J}$ denote diabatic states. The diagonal terms of the Hamiltonian are split as $H_{II}=H_{II,\rm l}+H_{II,\rm q}+H_{II,\rm ah}$ into a linear vibronic term
\begin{equation}
	H_{II,\rm l} = E_{II}+\sum_m \frac{1}{2} \omega_m(q_m^2+p_m^2)+\sum_m\kappa_{II}^m q_m,
\end{equation}
and a quadratic (frequency-shift) term
\begin{equation}
    H_{II,\rm q} = \sum_m \gamma_{II}^m q^2_m,
\end{equation}
with the dimensionless coordinate $q_m$ and momentum $p_m$ of the vibrational mode $m$ with frequency $\omega_m$. The diagonal electronic energies are denoted by $E$, the linear coupling constants $\kappa$, and frequency shifts by $\gamma$. Further, the anharmonic correction is given by
\begin{equation}
	H_{II,\rm ah} = \sum_{m\in\mathcal{A}}k^m_{II}q_m+g^m_{II}q_m^2+\eta^m_{II}q_m^3+\lambda^m_{II}q_m^4,
\end{equation}
where $\mathcal{A}$ is a set of anharmonic vibrational modes. The cubic coupling terms are denoted by $\eta$ and quartic coupling terms by $\lambda$. The corrections to the linear and quadratic coupling terms upon anharmonic fitting are denoted $k$ and $g$, respectively.
The off-diagonal terms include a linear coupling and are given by
\begin{equation}
	V_{IJ}=E_{IJ}+\sum_m\kappa_{IJ}^m q_m.
\end{equation}
In this work, the linear vibronic coupling Hamiltonian (from Ref.~\onlinecite{thalmann2026unraveling}) is described by
\begin{align}
    \mathcal{H}_\mathrm{lvc} = \sum_I H_{II,\rm l} \ket{I}\bra{I} + \sum_{I>J} (V_{IJ}\ket{I}\bra{J}+h.c.),
\end{align}
while the quadratic vibronic coupling Hamiltonian is referred to as 
\begin{align}
    \mathcal{H}_\mathrm{qvc} = \sum_I (H_{II,\rm l}+H_{II,\rm q}) \ket{I}\bra{I} + \sum_{I>J} (V_{IJ}\ket{I}\bra{J}+h.c.).
\end{align}
Adding the anharmonic correction to the Hamiltonian is indicated with a subscript '$+$', i.e.,
\begin{align}
    \begin{split}
        \mathcal{H}_\mathrm{qvc+} &= \sum_I (H_{II,\rm l}+H_{II,\rm q}+H_{II,\rm ah}) \ket{I}\bra{I} \\
        &+ \sum_{I>J} (V_{IJ}\ket{I}\bra{J}+h.c.),
    \end{split}
\end{align}
describes the full Hamiltonian that includes both quadratic and anharmonic corrections.
All the model Hamiltonians include the 48 vibrational modes with the strongest vibronic coupling obtained through the truncation criteria $\omega_m>100$~cm$^{-1}$ and $\kappa^2/(2\omega^2)>0.275$. Their parametrization was performed using \textit{ab initio} multireference perturbation theory as described in Ref.~\onlinecite{thalmann2026unraveling}. In short, first the geometry was relaxed to the ground state equilibrium structure using density functional theory (DFT). The 19 lowest-lying electronic states were calculated using a state-averaged complete active-space self-consistent field theory (CASSCF) with basis set cc-pVDZ~\cite{dunning1989gaussian}, and an active space of 8 orbitals and 8 electrons. To account for dynamic correlation, we used the second-order extended multiconfigurational quasidegenerate perturbation theory (XMCQDPT2)~\cite{granovsky2011extended} including an intruder avoidance shift of 0.02~(au)$^2$. Further, the adiabatic electronic states were transformed into diabatic states using the fourfold way diabatization scheme~\cite{nakamura2001direct,nakamura2002direct,nakamura2003extension}. The vibrational modes and their frequencies were calculated at the DFT level of theory while the molecular system was distorted along the vibrational modes and the coupling constants were extracted using polynomial fitting functions. The electronic structure calculations were carried out using the Turbomole V7.5 package~\cite{turbomolea} and GAMESS 2020 R2~\cite{barca2020recenta}.

\begin{figure*}[ht]
    \centering
    \includegraphics[width=\linewidth]{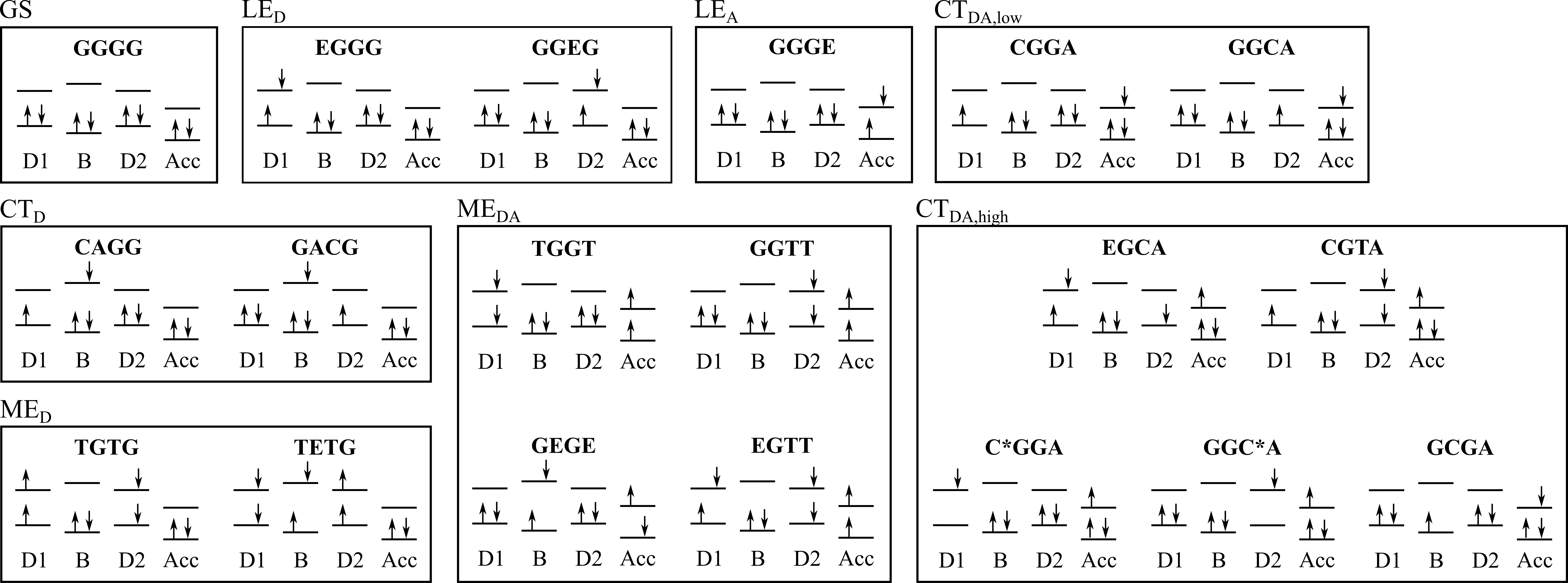}
    \caption{Characterization and grouping of the 19 diabatic states of the DADB-TCNQ complex. The bottom and top bars describe the localized diabatic molecular orbitals in the two diazadiborine rings (D1 and D2), the tetrachlorophenylene bridge (B), and the acceptor (Acc). The arrows denote the electron occupation and their spin.}
    \label{fig:char}
\end{figure*}

The characters of the 19 diabatic states of DADB-TCNQ defined by their largest coefficient configuration state function are provided in \autoref{fig:char}. The complex is split into four parts, the two diazadiborine chromophore units (D1 and D2), the tetrachlorophenylene bridge (B) of the donor, and the acceptor (Acc). The top and bottom lines describe the localized diabatic molecular orbitals and the arrows denote the spin up and down electrons. The four letters are matched to the different parts of the complex and describe the states character in D1, B, D2, and Acc, respectively. The letter G describes a ground state, A an anion, C a cation ($^*$ indicates an excited cation), E an excited state, and T a triplet or multiexcitonic state character. For a clearer understanding, the states are divided into subgroups (see~\autoref{fig:struc}). The first group includes the locally excited states LE of which two, a higher-lying LE$_\mathrm{D}^a$ (GGEG) and a lower-lying state LE$_\mathrm{D}^b$ (EGGG), are located in the donor, and one, LE$_\mathrm{A}$ (GGGE), is located in the acceptor molecule. LE$_\mathrm{D}^a$ and LE$_\mathrm{D}^b$ each have their excitation in one of the donor diazadiborine moieties. The second group comprises the charge transfer states CT, which are either intramolecular in the donor molecule, CT$_\mathrm{D}$, or intermolecular, CT$_\mathrm{DA}$. The CT$_\mathrm{DA}$ states further split into energetically high-lying  CT$_\mathrm{DA,high}$ states and low-lying CT$_\mathrm{DA,low}$ states. Similar to the LE$_\mathrm{D}$ states, the CT$_\mathrm{DA,low}$ group include only two states CT$_\mathrm{DA,low}^{a}$ (GGCA) and CT$_\mathrm{DA,low}^{b}$ (CGGA) each with their formal cation located in one of the donor diazadiborine moieties. The third group consists of the multiexcitonic states ME, which are either intramolecular, ME$_\mathrm{D}$, having two triplets in the donor molecule, or intermolecular, ME$_\mathrm{DA}$, with an excitation/triplet in the TCNQ acceptor. In other words, charge and energy transfer to the acceptor molecule are measured in terms of the CT$_\mathrm{DA}$ and ME$_\mathrm{DA}$ populations, respectively.

The quantum dynamical simulations were performed using the multilayer formulation of the multiconfiguration time-dependent Hartree method (ML-MCTDH)~\cite{meyer1990multiconfigurational,manthe1992wavepacket,beck2000multiconfiguration,wang2003multilayer,manthe2008multilayer,vendrell2011multilayer}. The dynamics were studied by analyzing the time evolution of the population of the diabatic state $I$ as an observable given by
\begin{equation}
	P_I(t) = \mathrm{Tr}\{\ket{I}\bra{I}\rho(t)\}
\end{equation}
with the density operator $\rho(t)$ defined by
\begin{equation}
	\rho(t)=e^{-i\mathcal{H}t}\rho_0e^{i\mathcal{H}t}
\end{equation}
with $\rho_0 = \ket{\Psi_0}\ket{0_0}\bra{0_0}\bra{\Psi_0}$ the density operator at the initial time. Here, $\ket{\Psi_0}$ is the initial diabatic electronic state, and $\ket{0_0}$ the lowest vibrational state of the electronic ground state. In this work, the initial diabatic state $\ket{\Psi_0}$ is set to the energetically higher-lying locally excited state LE$^a_\mathrm{D}$ in all the dynamical simulations, assuming its instantaneous and complete population after photoexcitation. The quantum dynamical simulations were performed using the Heidelberg MCTDH package~\cite{worthmctdh}. 

The mixed quantum--classical simulations are performed using FSSH\cite{tully1990moleculara} and multi-state MASH\cite{runeson2023multistate}. The initial state of the nuclei distribution was sampled using the Wigner distribution at zero temperature. The FSSH simulations employed velocity rescaling along the non-adiabatic coupling vector, with reversal along the same direction at frustrated hops. In the multi-state MASH simulations the initial state was initialized using focused initial conditions\cite{runeson2024exciton} and by construction hop to the adiabatic state with the highest instantaneous population. For each mixed quantum--classical simulation, $10^4$ trajectories were propagated with a 0.1\,fs time step. More information and further computational details of the simulations are presented in the supplementary material.
\section{Results}

Here, we first analyze exact quantum dynamical simulations using ML-MCTDH in a reduced model Hamiltonian including anharmonic vibrational modes in \autoref{sec:red}. Afterwards in \autoref{sec:val}, we validate mixed quantum--classical simulations and compare them to the exact quantum dynamical simulations for the reduced and linear vibronic coupling models. Finally, in \autoref{sec:inf} we use mixed quantum--classical simulations to investigate the influence of anharmonicity and higher-order couplings on SF, charge and energy transfer processes.

\subsection{Quantum dynamics of a reduced model with anharmonic vibrations}\label{sec:red}

\begin{figure}[b]
	\centering
	\includegraphics{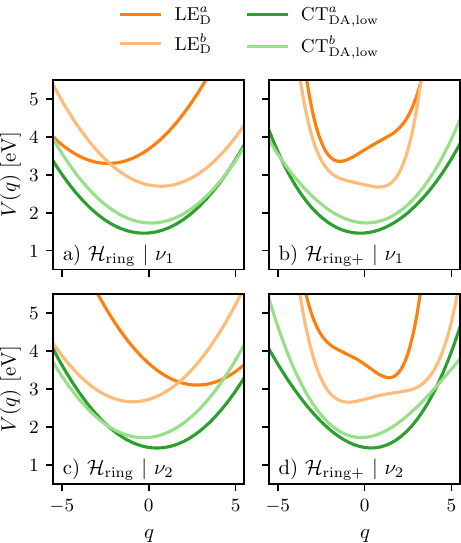}
	\caption{Diabatic potential energy surfaces of the anharmonic trigonal ring-breathing vibrational modes $\nu1$ and $\nu2$. (a,c) and (b,d) show the potential energy surfaces of selected electronic states along the vibrational modes $\nu_1$ and $\nu_2$ for $\mathcal{H}_\mathrm{ring}$ and $\mathcal{H}_\mathrm{ring+}$, respectively.\label{fig:PES}}
\end{figure}

As shown in our previous study~\cite{thalmann2026unraveling}, the most important modes for driving the charge and energy transfer processes are five ring-breathing modes with frequencies ranging from $1000~$cm$^{-1}<\omega<1200$~cm$^{-1}$. We consider a reduced linear vibronic coupling model consisting of only these 5 modes, which will be referred to as $\mathcal{H}_\mathrm{ring}$. Of this 5-mode subset, the two trigonal ring-breathing modes $\nu_1$ with $\omega = 1122.48$~cm$^{-1}$ and $\nu_2$ with $\omega = 1179.16$~cm$^{-1}$ exhibit strongly anharmonic potential energy surfaces (see \autoref{fig:PES}). The expansion of $\mathcal{H}_\mathrm{ring}$ to include their anharmonicity with $\mathcal{A}=\{\nu_1,\nu_2\}$ will be referred to as $\mathcal{H}_\mathrm{ring+}$. The coupling to the remaining three modes is kept linear, i.e., $\gamma_{II}^m=0$. To assess the impact of this anharmonic behavior, we compare the population dynamics of the reduced model with and without the anharmonic terms.

\begin{figure}[ht]
    \centering
    \includegraphics{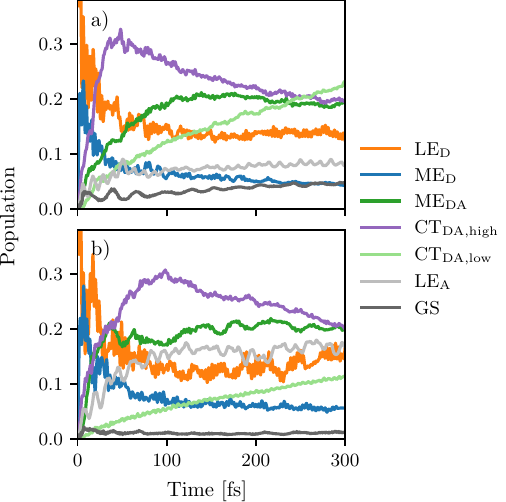}
    \caption{Exact quantum time evolution of the population of selected states based on a) $\mathcal{H}_\mathrm{ring}$ and b) $\mathcal{H}_\mathrm{ring+}$.\label{fig:ring_anh}}
\end{figure}

\autoref{fig:ring_anh} shows the time evolution of selected state populations for a) $\mathcal{H}_\mathrm{ring}$, previously discussed in Ref.~\onlinecite{thalmann2026unraveling}, and b) $\mathcal{H}_\mathrm{ring+}$ accounting for the anharmonicity in the $\nu_1$ and $\nu_2$ trigonal vibrational modes. For both models, the ME$_\mathrm{D}$ states are almost instantly populated after the initial excitation. Thereafter, the populations of the LE$_\mathrm{D}$ and ME$_\mathrm{D}$ states decrease, while the intermolecular ME$_\mathrm{DA}$ states, CT$_\mathrm{DA}$ states and  the locally excited state on the TCNQ acceptor LE$_\mathrm{A}$ increase over time. Including the anharmonicity in the ring-breathing modes results in a more rapid increase of the ME$_\mathrm{DA}$ population within the initial 50\,fs, indicating a faster intermolecular charge and energy transfer process. Furthermore, the population of the high-lying intermolecular CT$_\mathrm{DA,high}$ states exhibit a slower decrease after $\sim 100$\,fs than that observed for the harmonic model. The most prominent difference, however, lies in the population of the low-lying states. Including anharmonicity halves the population of the low-lying intermolecular CT$_\mathrm{DA,low}$ states, strongly reduces the population of GS and increases that of the LE$_\mathrm{A}$ state. Thus, the undesired transfer to low-lying charge transfer states is significantly reduced when anharmonic effects are incorporated in the 5-mode model. 

\begin{figure*}[ht]
	\centering
	\includegraphics{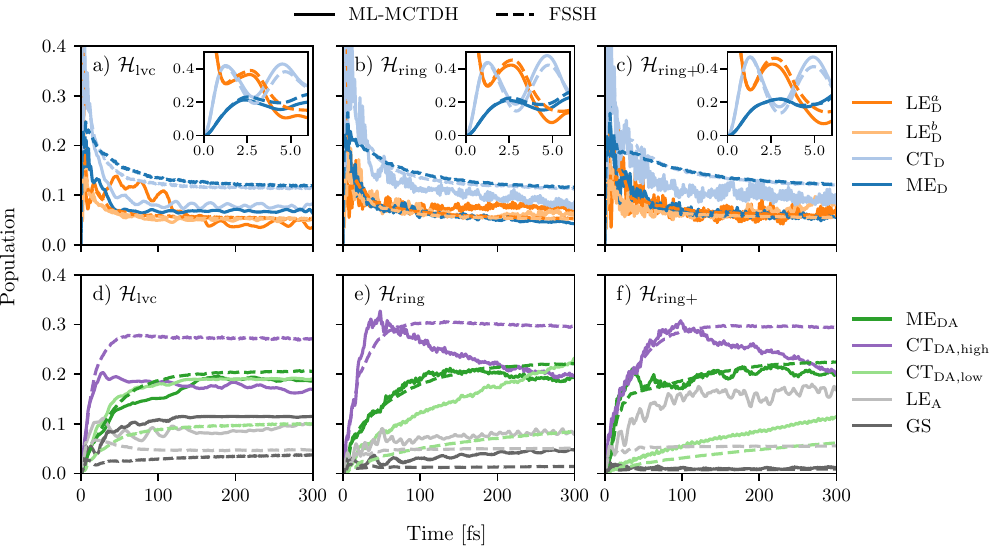}
	\caption{Comparison between the ML-MCTDH (solid lines) and FSSH (dashed lines) simulations for the first 300\,fs of (a,d) $\mathcal{H}_\mathrm{lvc}$, (b,e) $\mathcal{H}_\mathrm{ring}$, and (c,f) $\mathcal{H}_\mathrm{ring+}$. The insets provide the short-time dynamics up to 6\,fs.\label{fig:MCTDHvsFSSH}}
\end{figure*}

A reason for this behavior can be found analyzing the diabatic potential energy surfaces (PES) of the LE$_\mathrm{D}^{a/b}$ and CT$_\mathrm{DA,low}^{a/b}$ states along the vibrational modes $\nu1$ and $\nu2$ (see \autoref{fig:PES}). As can be observed, for the harmonic linear vibronic coupling model the PES of both LE$_\mathrm{D}$ states cross those of the CT$_\mathrm{DA,low}$ states along both vibrational modes, while this is not the case for the anharmonic model. Hence, a transfer of population from the LE$_\mathrm{D}$ to the CT$_\mathrm{DA,low}$ states is less likely  when anharmonic effects are taken into account, resulting in a lower population of these states, therefore enhancing the intramolecular SF process and the subsequent charge and energy transfer.

\subsection{Validation of mixed quantum--classical simulations}\label{sec:val}

One of the objectives of this work is to investigate the influence of anharmonicity on the 48-mode model system. Since full quantum dynamical calculations including anharmonicity are currently challenging for the large number of vibrational modes and electronic states included in the model, we performed mixed quantum--classical simulations using FSSH~\cite{tully1990moleculara} and MASH~\cite{runeson2023multistate}. In this section, we show that these simulations qualitatively reproduce the full quantum dynamics. \autoref{fig:MCTDHvsFSSH} shows the time evolution of the population for different diabatic state groups for the model Hamiltonians $\mathcal{H}_\mathrm{lvc}$, $\mathcal{H}_\mathrm{ring}$, and $\mathcal{H}_\mathrm{ring+}$ obtained using ML-MCTDH (solid lines) and FSSH (dashed lines) simulations. The top panels a)--c) show the populations of the states participating in intramolecular SF (LE$_\mathrm{D}$, CT$_\mathrm{D}$, and ME$_\mathrm{D}$) with the inset providing the dynamics for the first 6\,fs. The dynamics of the remaining states are shown in the bottom panel d)--f). For the short-time dynamics depicted in the inset, FSSH closely reproduces the ML-MCTDH populations in all three models. After 20\,fs, FSSH overestimates the population of the higher-lying states CT$_\mathrm{D}$, ME$_\mathrm{D}$ and CT$_\mathrm{DA,high}$ and underestimates the population of the low-lying states CT$_\mathrm{DA,low}$, LE$_\mathrm{A}$, and, in the two harmonic models, that of  GS. The population of the LE$_\mathrm{D}$ and ME$_\mathrm{DA}$ states is well reproduced, except that FSSH smoothens the rapid oscillations observed in the exact quantum simulations. Overall, FSSH reproduces the main features of the dynamics, and, crucially, it displays the same trend of changes between $\mathcal{H}_\mathrm{lvc}$, $\mathcal{H}_\mathrm{ring}$, and $\mathcal{H}_\mathrm{ring+}$ obtained with the full quantum dynamics simulations.

\begin{figure*}[ht]
	\centering
	\includegraphics{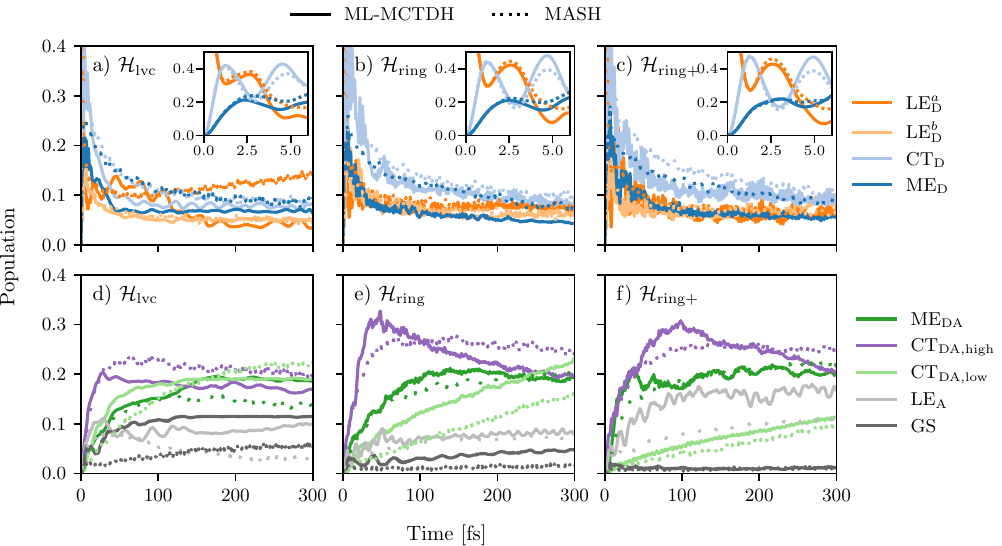}
	\caption{Comparison between the ML-MCTDH (solid lines) and MASH (dotted lines) simulations for the first 300\,fs of (a,d) $\mathcal{H}_\mathrm{lvc}$, (b,e) $\mathcal{H}_\mathrm{ring}$, and (c,f) $\mathcal{H}_\mathrm{ring+}$. The insets provide the short-time dynamics up to 6\,fs.\label{fig:MCTDHvsMASH}}
\end{figure*}

\autoref{fig:MCTDHvsMASH} presents the comparison between the ML-MCTDH (solid lines) and MASH (dotted lines) simulations for the three models $\mathcal{H}_\mathrm{lvc}$, $\mathcal{H}_\mathrm{ring}$, and $\mathcal{H}_\mathrm{ring+}$. As mentioned above, the top panels a)--c) show the populations of the states involved in the intramolecular SF process, while d)--e) provide the dynamics of the remaining states. Like FSSH, MASH reproduces the short time dynamics obtained with ML-MCTDH for all three models. At first glance, MASH seems to reproduce the dynamics better than FSSH. Specifically, for model $\mathcal{H}_\mathrm{lvc}$, the CT$_\mathrm{D}$, ME$_\mathrm{D}$, low-lying CT$_\mathrm{DA,low}$ and high-lying CT$_\mathrm{DA,high}$ states are closer to the ML-MCTDH reference populations. However, the ME$_\mathrm{DA}$ state populations are slightly lower and the initial LE$_\mathrm{D}^a$ state shows an unphysical increase in population after roughly $100$\,fs. These discrepancies are not found in the simulations of the two reduced models $\mathcal{H}_\mathrm{ring}$ and $\mathcal{H}_\mathrm{ring+}$. Similarly, the MASH populations are in good agreement with the ML-MCTDH populations, showing only larger deviations for the CT$_\mathrm{DA}$ and GS states in the case of $\mathcal{H}_\mathrm{ring}$, and for the LE$_\mathrm{A}$ states in the case of $\mathcal{H}_\mathrm{ring+}$. All in all, MASH correctly reproduces the main features of the dynamics, apart from the unphysical increase in the population of the initial state in the $\mathcal{H}_\mathrm{lvc}$ model. Interestingly, it is capable to reproduce the quenching of the CT$_\mathrm{DA,low}$ states that shows up when $\mathcal{H}_\mathrm{ring}$ is modified to account for anharmonic effects  ($\mathcal{H}_\mathrm{ring+}$). 

\subsection{Influence of anharmonicity and higher-order terms}\label{sec:inf}

Having validated the mixed quantum--classical methods, we next analyze the dynamics obtained using both FSSH and MASH for the expanded model Hamiltonians $\mathcal{H}_\mathrm{lvc+}$ (which includes anharmonic corrections to $\nu_1$ and $\nu_2$) and $\mathcal{H}_\mathrm{qvc+}$ (which, in addition, incorporates quadratic corrections to all modes).
\begin{figure*}[ht]
	\centering
	\includegraphics{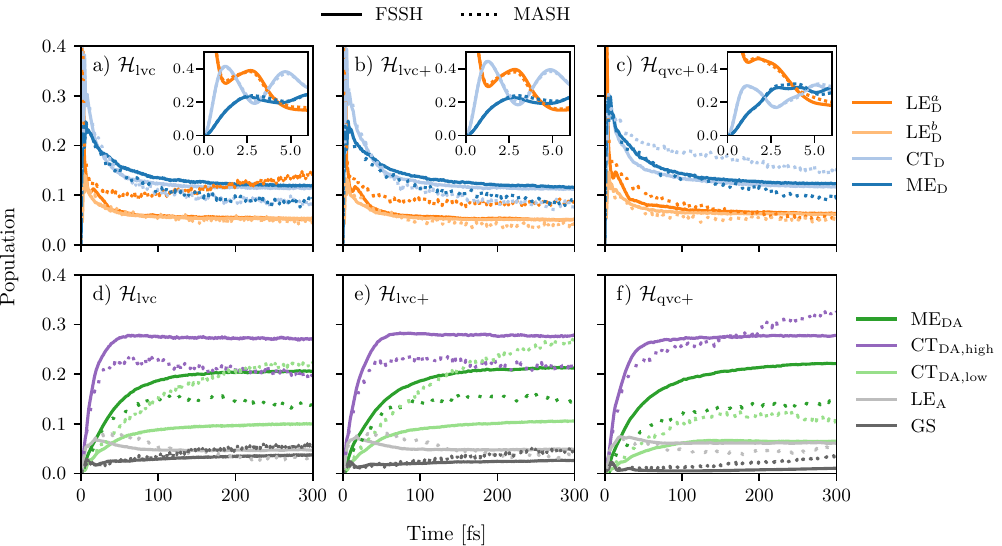}
	\caption{Mixed quantum--classical time evolution of the population of selected states using FSSH (solid line) and MASH (dotted line) based on (a,d) $\mathcal{H}_\mathrm{lvc}$, (b,e) $\mathcal{H}_\mathrm{lvc+}$, and (c,f) $\mathcal{H}_\mathrm{qvc+}$. The insets provide the short-time dynamics up to 6\,fs.\label{fig:full_anh}}
\end{figure*}
\autoref{fig:full_anh} presents the comparison of the FSSH (solid lines) and MASH (dotted lines) population dynamics for the three models up to $300$\,fs. The insets show the short-time dynamics up to 6\,fs. The results show that the dynamics obtained with FSSH using $\mathcal{H}_\mathrm{lvc}$ and $\mathcal{H}_\mathrm{lvc+}$ model Hamiltonians are quite similar, showing only  minor differences in the population of the GS. On the other hand, when the quadratic terms are incorporated in the model ($\mathcal{H}_\mathrm{qvc+}$), the dynamics show a slightly different behavior. In the short-time window, the oscillations are suppressed, the population of the CT$_\mathrm{D}$ states shows a slightly lower value, and the ME$_\mathrm{D}$ population slightly increases at the end of simulation time. In other words, more intramolecular triplet-pair states are populated and the intramolecular SF pathway is slightly enhanced by the quadratic couplings. In addition, the CT$_\mathrm{DA,low}$ and GS populations are lower than those obtained for the $\mathcal{H}_\mathrm{lvc}$ and $\mathcal{H}_\mathrm{lvc+}$ model Hamiltonians, yet they show the same qualitative behaviour (plateau) at longer times. Regarding the results obtained with MASH, the dynamics obtained with $\mathcal{H}_\mathrm{lvc}$ and $\mathcal{H}_\mathrm{lvc+}$ model Hamiltonians are mostly similar, except for the populations of the LE$_\mathrm{D}^a$ and CT$_\mathrm{DA,low}$ states. Thus, the unphysical population increase at long times of the initial LE$_\mathrm{D}^a$ state after $\sim100$\,fs vanishes when adding the anharmonic potential ($\mathcal{H}_\mathrm{lvc+}$). This also results in an increase in the CT$_\mathrm{DA,low}$ population after $\sim100$\,fs. However, the unphysical backtransfer to the initial state limits the comparison between the two models. For $\mathcal{H}_\mathrm{qvc+}$ the short-time dynamics is similar to that obtained with the FSSH simulation. However, some differences are noted for longer simulation times. In detail, the population of the CT$_\mathrm{D}$ states, although displaying the same qualitative plateau-like behavior shown by the FSSH simulation, reaches a higher value at the end of the simulation time. On the other hand, the LE$_\mathrm{D}^a$ state population shows the opposite trend, reaching lower population values at the end of the simulation time. In addition, the CT$_\mathrm{DA,high}$ states population, instead of reaching a plateau as in the FSSH case, steadily increases over time. However, the largest difference is noted for the CT$_\mathrm{DA,low}$ and GS states, that show a significant population decrease when adding the quadratic coupling terms. 

Overall, the FSSH and MASH simulations align on several significant results. Adding the anharmonic correction to the linear vibronic coupling model does not change the dynamics significantly, in contrast to what was observed for the reduced 5-mode model. The quadratic correction does notably change the dynamics: the intramolecular SF mechanism (LE$_\mathrm{D}\rightarrow$ CT$_\mathrm{D}\rightarrow$ ME$_\mathrm{D}$) is enhanced, while the transfer to the low-lying CT$_\mathrm{DA,low}$ and GS states is reduced. Although the relative populations of the individual states change, the fundamental mechanisms of singlet fission, charge transfer, and energy transfer remain unchanged. Therefore, a linear vibronic coupling Hamiltonian remains well suited for a qualitative analysis of complex mechanisms, whereas quantitative accuracy requires higher-order terms (of which the frequency shifts are most important). The accuracy of the FSSH and MASH methods is generally not high enough to quantitatively capture these subtle effects, but nevertheless enable computationally efficient simulations able to describe all the involved pathways at the expense of slightly reduced accuracy compared to fully quantum dynamics. Therefore, the choice of a suitable model and dynamical method remains a trade-off between computational cost and quantitative accuracy.
\section{Conclusion}

In this work, we verified the suitability of the linear vibronic coupling Hamiltonian for the description of singlet fission--active donor--acceptor complexes. Specifically, we investigated the influence of anharmonicity and quadratic couplings in a complex consisting of a bis(diazadiborine)-based chromophore as donor and tetracyanoquinodimethane as acceptor molecule. To account for anharmonicity, we expanded the vibronic model Hamiltonian by an anharmonic potential based on \textit{ab initio} high level multireference perturbation theory calculations. We analyzed the impact of the anharmonicity in the trigonal ring-breathing modes of the tetrachlorophenylene bridge as well as frequency shifts on the dynamics using quantum dynamical and mixed quantum-classical simulations.

We showed that in a reduced model Hamiltonian, anharmonicity strongly suppresses the undesired charge and energy transfer to low-lying intermolecular charge transfer states. Furthermore, we showed that mixed quantum--classical simulations reproduce the main features of the exact quantum results, which validates their use for investigating anharmonic effects also in models that are currently computationally unfeasible with exact quantum dynamics. When including anharmonicity in a linear vibronic coupling model Hamiltonian incorporating 48 vibrational modes, the mixed quantum--classical simulations revealed a minor effect of anharmonicity on SF, charge transfer and energy transfer processes in the complex. On the other hand, when incorporating quadratic electron-vibrational couplings (frequency shifts), the efficiency of intramolecular SF in the donor is enhanced and the transfer to low-lying intermolecular charge transfer states and to the ground state is suppressed. 
While higher-order couplings and exact quantum dynamics are required for quantitative accuracy, a linear vibronic coupling Hamiltonian combined with mixed quantum--classical methods like FSSH or MASH reliably captures the fundamental mechanisms of singlet fission, charge transfer, and energy transfer. Overall, selecting the appropriate Hamiltonian for the investigation of novel singlet fission--based molecular systems remains a trade-off between cost and accuracy.

\section*{Supplementary Material}

The supplementary material includes further computational details of the potential energy surfaces, fitting procedures, and quantum dynamical simulations, as well as the parameters of the vibronic coupling models.
\section*{Acknowledgements} \label{sec:acknowledgements}

We gratefully acknowledge the funding from the German Research Foundation (DFG) through the RTG 2717 and a research grant. Furthermore, the authors acknowledge support by the state of Baden-Württemberg through bwHPC and the DFG through Grant No. INST 40/575-1 FUGG (JUSTUS 2 cluster). The authors gratefully acknowledge the computing time made available to them on the high-performance computer Noctua 2 at the NHR Center Paderborn Center for Parallel Computing (PC2). This center is jointly supported by the Federal Ministry of Research, Technology and Space and the state governments participating in the National High-Performance Computing (NHR) joint funding program (www.nhr-verein.de/en/our-partners). J.E.R. acknowledges a Research Fellowship from the Alexander von Humboldt Foundation. P.B.C. acknowledges the financial support under Grant No. PID2021-124080OB-I00 and PID2024-159750NB-I00 funded by MICIU/AEI/10.13039/501100011033 and by ERDF/EU.

\def\bibsection{\section*{References}}

\bibliography{library}

@article{aboutaka2023groundstate,
  title = {Ground-{{State Orbital Analysis Predicts S}}{\textsubscript{1}} {{Charge Transfer}} in {{Donor}}–{{Acceptor Materials}}},
  author = {Abou Taka, Ali and Herbert, John M. and McCaslin, Laura M.},
  year = 2023,
  month = dec,
  journal = {J. Phys. Chem. Lett.},
  volume = {14},
  number = {49},
  pages = {11063--11068},
  issn = {1948-7185, 1948-7185},
  doi = {10.1021/acs.jpclett.3c02787},
  urldate = {2024-09-24},
  copyright = {https://doi.org/10.15223/policy-029}
}

@article{alvertis2022importance,
  title = {Importance of Vibrational Anharmonicity for Electron-Phonon Coupling in Molecular Crystals},
  author = {Alvertis, Antonios M. and Engel, Edgar A.},
  year = 2022,
  month = may,
  journal = {Phys. Rev. B},
  volume = {105},
  number = {18},
  pages = {L180301},
  issn = {2469-9950, 2469-9969},
  doi = {10.1103/PhysRevB.105.L180301},
  urldate = {2026-05-06}
}

@article{baldacchino2022singlet,
  title = {Singlet Fission Photovoltaics: {{Progress}} and Promising Pathways},
  shorttitle = {Singlet Fission Photovoltaics},
  author = {Baldacchino, Alexander J. and Collins, Miles I. and Nielsen, Michael P. and Schmidt, Timothy W. and McCamey, Dane R. and Tayebjee, Murad J. Y.},
  year = 2022,
  month = jun,
  journal = {Chem. Phys. Rev.},
  volume = {3},
  number = {2},
  pages = {021304},
  issn = {2688-4070},
  doi = {10.1063/5.0080250},
  urldate = {2024-01-19}
}

@article{barca2020recenta,
  title = {Recent Developments in the General Atomic and Molecular Electronic Structure System},
  author = {Barca, Giuseppe M. J. and Bertoni, Colleen and Carrington, Laura and Datta, Dipayan and De Silva, Nuwan and Deustua, J. Emiliano and Fedorov, Dmitri G. and Gour, Jeffrey R. and Gunina, Anastasia O. and Guidez, Emilie and Harville, Taylor and Irle, Stephan and Ivanic, Joe and Kowalski, Karol and Leang, Sarom S. and Li, Hui and Li, Wei and Lutz, Jesse J. and Magoulas, Ilias and Mato, Joani and Mironov, Vladimir and Nakata, Hiroya and Pham, Buu Q. and Piecuch, Piotr and Poole, David and Pruitt, Spencer R. and Rendell, Alistair P. and Roskop, Luke B. and Ruedenberg, Klaus and Sattasathuchana, Tosaporn and Schmidt, Michael W. and Shen, Jun and Slipchenko, Lyudmila and Sosonkina, Masha and Sundriyal, Vaibhav and Tiwari, Ananta and Galvez Vallejo, Jorge L. and Westheimer, Bryce and Włoch, Marta and Xu, Peng and Zahariev, Federico and Gordon, Mark S.},
  year = 2020,
  month = apr,
  journal = {J. Chem. Phys.},
  volume = {152},
  number = {15},
  pages = {154102},
  issn = {0021-9606, 1089-7690},
  doi = {10.1063/5.0005188},
  urldate = {2024-01-24}
}

@article{beck2000multiconfiguration,
  title = {The Multiconfiguration Time-Dependent {{Hartree}} ({{MCTDH}}) Method: A Highly Efficient Algorithm for Propagating Wavepackets},
  shorttitle = {The Multiconfiguration Time-Dependent {{Hartree}} ({{MCTDH}}) Method},
  author = {Beck, M. H. and Jäckle, A. and Worth, G. A. and Meyer, H.-D.},
  year = 2000,
  month = jan,
  journal = {Phys. Rep.},
  volume = {324},
  number = {1},
  pages = {1--105},
  issn = {03701573},
  doi = {10.1016/S0370-1573(99)00047-2},
  urldate = {2024-01-19}
}

@article{berkelbach2013microscopic,
  title = {Microscopic Theory of Singlet Exciton Fission. {{I}}. {{General}} Formulation},
  author = {Berkelbach, Timothy C. and Hybertsen, Mark S. and Reichman, David R.},
  year = 2013,
  month = mar,
  journal = {J. Chem. Phys.},
  volume = {138},
  number = {11},
  pages = {114102},
  issn = {0021-9606, 1089-7690},
  doi = {10.1063/1.4794425},
  urldate = {2024-01-19}
}

@article{casanova2018theoretical,
  title = {Theoretical {{Modeling}} of {{Singlet Fission}}},
  author = {Casanova, David},
  year = 2018,
  month = aug,
  journal = {Chem. Rev.},
  volume = {118},
  number = {15},
  pages = {7164--7207},
  issn = {0009-2665, 1520-6890},
  doi = {10.1021/acs.chemrev.7b00601},
  urldate = {2024-01-19}
}

@article{daiber2021realistic,
  title = {Realistic {{Efficiency Limits}} for {{Singlet-Fission Silicon Solar Cells}}},
  author = {Daiber, Benjamin and {van den Hoven}, Koen and Futscher, Moritz H. and Ehrler, Bruno},
  year = 2021,
  month = aug,
  journal = {ACS Energy Lett.},
  volume = {6},
  number = {8},
  pages = {2800--2808},
  issn = {2380-8195, 2380-8195},
  doi = {10.1021/acsenergylett.1c00972},
  urldate = {2024-09-23},
  copyright = {https://creativecommons.org/licenses/by-nc-nd/4.0/}
}

@article{dunning1989gaussian,
  title = {Gaussian Basis Sets for Use in Correlated Molecular Calculations. {{I}}. {{The}} Atoms Boron through Neon and Hydrogen},
  author = {Dunning, Thom H.},
  year = 1989,
  month = jan,
  journal = {J. Chem. Phys.},
  volume = {90},
  number = {2},
  pages = {1007--1023},
  issn = {0021-9606, 1089-7690},
  doi = {10.1063/1.456153},
  urldate = {2024-09-26}
}

@article{granovsky2011extended,
  title = {Extended Multi-Configuration Quasi-Degenerate Perturbation Theory: {{The}} New Approach to Multi-State Multi-Reference Perturbation Theory},
  shorttitle = {Extended Multi-Configuration Quasi-Degenerate Perturbation Theory},
  author = {Granovsky, Alexander A.},
  year = 2011,
  month = jun,
  journal = {J. Chem. Phys.},
  volume = {134},
  number = {21},
  pages = {214113},
  issn = {0021-9606, 1089-7690},
  doi = {10.1063/1.3596699},
  urldate = {2024-01-19}
}

@article{hart2018femtosecond,
  title = {Femtosecond Stimulated {{Raman}} Evidence for Charge-Transfer Character in Pentacene Singlet Fission},
  author = {Hart, Stephanie~M. and Silva, W. Ruchira and Frontiera, Renee R.},
  year = 2018,
  journal = {Chem. Sci.},
  volume = {9},
  number = {5},
  pages = {1242--1250},
  issn = {2041-6520, 2041-6539},
  doi = {10.1039/C7SC03496B},
  urldate = {2026-05-08}
}

@article{ito2018moleculara,
  title = {Molecular Design for Efficient Singlet Fission},
  author = {Ito, Soichi and Nagami, Takanori and Nakano, Masayoshi},
  year = 2018,
  month = mar,
  journal = {J. Photochem. Photobiol. C: Photochem. Rev.},
  volume = {34},
  pages = {85--120},
  issn = {13895567},
  doi = {10.1016/j.jphotochemrev.2018.01.002},
  urldate = {2024-01-19}
}

@article{liu2022effects,
  title = {Effects of the {{Separation Distance}} between {{Two Triplet States Produced}} from {{Intramolecular Singlet Fission}} on the {{Two-Electron-Transfer Process}}},
  author = {Liu, Heyuan and Wang, Xiangyang and Ma, Lishuang and Wang, Weijie and Liu, Shanshan and Zhou, Jun and Su, Pengkun and Liu, Zhaobin and Li, Zhi and Lin, Xufeng and Chen, Yanli and Li, Xiyou},
  year = 2022,
  month = aug,
  journal = {J. Am. Chem. Soc.},
  volume = {144},
  number = {34},
  pages = {15509--15518},
  issn = {0002-7863, 1520-5126},
  doi = {10.1021/jacs.2c03550},
  urldate = {2024-09-23},
  copyright = {https://doi.org/10.15223/policy-029}
}

@article{manthe1992wavepacket,
  title = {Wave-Packet Dynamics within the Multiconfiguration {{Hartree}} Framework: {{General}} Aspects and Application to {{NOCl}}},
  shorttitle = {Wave-Packet Dynamics within the Multiconfiguration {{Hartree}} Framework},
  author = {Manthe, U. and Meyer, H.-D. and Cederbaum, L. S.},
  year = 1992,
  month = sep,
  journal = {J. Chem. Phys.},
  volume = {97},
  number = {5},
  pages = {3199--3213},
  issn = {0021-9606, 1089-7690},
  doi = {10.1063/1.463007},
  urldate = {2024-01-24}
}

@article{manthe2008multilayer,
  title = {A Multilayer Multiconfigurational Time-Dependent {{Hartree}} Approach for Quantum Dynamics on General Potential Energy Surfaces},
  author = {Manthe, Uwe},
  year = 2008,
  month = apr,
  journal = {J. Chem. Phys.},
  volume = {128},
  number = {16},
  pages = {164116},
  issn = {0021-9606, 1089-7690},
  doi = {10.1063/1.2902982},
  urldate = {2025-06-17}
}

@article{meyer1990multiconfigurational,
  title = {The Multi-Configurational Time-Dependent {{Hartree}} Approach},
  author = {Meyer, H.-D. and Manthe, U. and Cederbaum, L.S.},
  year = 1990,
  month = jan,
  journal = {Chem. Phys. Lett.},
  volume = {165},
  number = {1},
  pages = {73--78},
  issn = {00092614},
  doi = {10.1016/0009-2614(90)87014-I},
  urldate = {2024-01-23}
}

@article{mies1964effects,
  title = {Effects of {{Anharmonicity}} on {{Vibrational Energy Transfer}}},
  author = {Mies, Frederick H.},
  year = 1964,
  month = jan,
  journal = {The Journal of Chemical Physics},
  volume = {40},
  number = {2},
  pages = {523--531},
  issn = {0021-9606, 1089-7690},
  doi = {10.1063/1.1725148},
  urldate = {2026-05-08}
}

@article{nakamura2001direct,
  title = {The Direct Calculation of Diabatic States Based on Configurational Uniformity},
  author = {Nakamura, Hisao and Truhlar, Donald G.},
  year = 2001,
  month = dec,
  journal = {J. Chem. Phys.},
  volume = {115},
  number = {22},
  pages = {10353--10372},
  issn = {0021-9606, 1089-7690},
  doi = {10.1063/1.1412879},
  urldate = {2024-01-19}
}

@article{nakamura2002direct,
  title = {Direct Diabatization of Electronic States by the Fourfold Way. {{II}}. {{Dynamical}} Correlation and Rearrangement Processes},
  author = {Nakamura, Hisao and Truhlar, Donald G.},
  year = 2002,
  month = sep,
  journal = {J. Chem. Phys.},
  volume = {117},
  number = {12},
  pages = {5576--5593},
  issn = {0021-9606, 1089-7690},
  doi = {10.1063/1.1500734},
  urldate = {2024-01-19}
}

@article{nakamura2003extension,
  title = {Extension of the Fourfold Way for Calculation of Global Diabatic Potential Energy Surfaces of Complex, Multiarrangement, Non-{{Born}}–{{Oppenheimer}} Systems: {{Application}} to {{HNCO}}({{S}},{{S1}})},
  shorttitle = {Extension of the Fourfold Way for Calculation of Global Diabatic Potential Energy Surfaces of Complex, Multiarrangement, Non-{{Born}}–{{Oppenheimer}} Systems},
  author = {Nakamura, Hisao and Truhlar, Donald G.},
  year = 2003,
  month = apr,
  journal = {J. Chem. Phys.},
  volume = {118},
  number = {15},
  pages = {6816--6829},
  issn = {0021-9606, 1089-7690},
  doi = {10.1063/1.1540622},
  urldate = {2024-01-19}
}

@article{nakamura2019quantitative,
  title = {Quantitative {{Sequential Photoenergy Conversion Process}} from {{Singlet Fission}} to {{Intermolecular Two-Electron Transfers Utilizing Tetracene Dimer}}},
  author = {Nakamura, Shunta and Sakai, Hayato and Nagashima, Hiroki and Kobori, Yasuhiro and Tkachenko, Nikolai V. and Hasobe, Taku},
  year = 2019,
  month = jan,
  journal = {ACS Energy Lett.},
  volume = {4},
  number = {1},
  pages = {26--31},
  issn = {2380-8195, 2380-8195},
  doi = {10.1021/acsenergylett.8b01964},
  urldate = {2024-01-19}
}

@article{pun2017triplet,
  title = {Triplet {{Harvesting}} from {{Intramolecular Singlet Fission}} in {{Polytetracene}}},
  author = {Pun, Andrew B. and Sanders, Samuel N. and Kumarasamy, Elango and Sfeir, Matthew Y. and Congreve, Daniel N. and Campos, Luis M.},
  year = 2017,
  month = nov,
  journal = {Adv. Mater.},
  volume = {29},
  number = {41},
  pages = {1701416},
  issn = {0935-9648, 1521-4095},
  doi = {10.1002/adma.201701416},
  urldate = {2024-09-23},
  copyright = {http://onlinelibrary.wiley.com/termsAndConditions\#am}
}

@article{rao2017harnessing,
  title = {Harnessing Singlet Exciton Fission to Break the {{Shockley}}–{{Queisser}} Limit},
  author = {Rao, Akshay and Friend, Richard H.},
  year = 2017,
  month = oct,
  journal = {Nat. Rev. Mater.},
  volume = {2},
  number = {11},
  pages = {17063},
  issn = {2058-8437},
  doi = {10.1038/natrevmats.2017.63},
  urldate = {2024-10-17}
}

@article{runeson2023multistate,
  title = {A Multi-State Mapping Approach to Surface Hopping},
  author = {Runeson, Johan E. and Manolopoulos, David E.},
  year = 2023,
  month = sep,
  journal = {J. Chem. Phys.},
  volume = {159},
  number = {9},
  pages = {094115},
  issn = {0021-9606, 1089-7690},
  doi = {10.1063/5.0158147},
  urldate = {2026-10-13},
  langid = {english}
}

@article{runeson2024exciton,
  title = {Exciton Dynamics from the Mapping Approach to Surface Hopping: Comparison with {{Förster}} and {{Redfield}} Theories},
  shorttitle = {Exciton Dynamics from the Mapping Approach to Surface Hopping},
  author = {Runeson, Johan E. and Fay, Thomas P. and Manolopoulos, David E.},
  year = 2024,
  journal = {Phys. Chem. Chem. Phys.},
  volume = {26},
  number = {6},
  pages = {4929--4938},
  issn = {1463-9076, 1463-9084},
  doi = {10.1039/D3CP05926J},
  urldate = {2026-11-13},
  langid = {english}
}

@article{schweicher2019chasing,
  title = {Chasing the “{{Killer}}” {{Phonon Mode}} for the {{Rational Design}} of {{Low}}‐{{Disorder}}, {{High}}‐{{Mobility Molecular Semiconductors}}},
  author = {Schweicher, Guillaume and D'Avino, Gabriele and Ruggiero, Michael T. and Harkin, David J. and Broch, Katharina and Venkateshvaran, Deepak and Liu, Guoming and Richard, Audrey and Ruzié, Christian and Armstrong, Jeff and Kennedy, Alan R. and Shankland, Kenneth and Takimiya, Kazuo and Geerts, Yves H. and Zeitler, J. Axel and Fratini, Simone and Sirringhaus, Henning},
  year = 2019,
  month = oct,
  journal = {Adv. Mater.},
  volume = {31},
  number = {43},
  pages = {1902407},
  issn = {0935-9648, 1521-4095},
  doi = {10.1002/adma.201902407},
  urldate = {2026-05-06}
}

@article{smith2010singlet,
  title = {Singlet {{Fission}}},
  author = {Smith, Millicent B. and Michl, Josef},
  year = 2010,
  month = nov,
  journal = {Chem. Rev.},
  volume = {110},
  number = {11},
  pages = {6891--6936},
  issn = {0009-2665, 1520-6890},
  doi = {10.1021/cr1002613},
  urldate = {2024-09-23}
}

@article{smith2013recent,
  title = {Recent {{Advances}} in {{Singlet Fission}}},
  author = {Smith, Millicent B. and Michl, Josef},
  year = 2013,
  month = apr,
  journal = {Annu. Rev. Phys. Chem.},
  volume = {64},
  number = {1},
  pages = {361--386},
  issn = {0066-426X, 1545-1593},
  doi = {10.1146/annurev-physchem-040412-110130},
  urldate = {2024-09-23}
}

@article{smorka2026mixed,
  title = {Mixed Quantum–Classical Simulations of Intramolecular Singlet Fission},
  author = {Smorka, Rudolf and Runeson, Johan E. and Thoss, Michael and Reddy, S. Rajagopala and Coto, Pedro B. and Mannouch, Jonathan R. and Richardson, Jeremy O.},
  year = 2026,
  month = jul,
  journal = {J. Chem. Phys.},
  volume = {165},
  number = {3},
  pages = {034302},
  issn = {0021-9606, 1089-7690},
  doi = {10.1063/5.0331797},
  urldate = {2026-11-18},
  langid = {english}
}

@article{tao2014electronically,
  title = {Electronically {{Nonadiabatic Dynamics}} in {{Singlet Fission}}: {{A Quasi-Classical Trajectory Simulation}}},
  shorttitle = {Electronically {{Nonadiabatic Dynamics}} in {{Singlet Fission}}},
  author = {Tao, Guohua},
  year = 2014,
  month = aug,
  journal = {J. Phys. Chem. C},
  volume = {118},
  number = {31},
  pages = {17299--17305},
  issn = {1932-7447, 1932-7455},
  doi = {10.1021/jp5038602},
  urldate = {2026-11-23},
  langid = {english}
}

@article{thalmann2026unraveling,
  title = {Unraveling {{Charge}} and {{Energy Transfer}} in a {{Singlet Fission Donor}}–{{Acceptor Complex}}: {{An}} {{{\emph{Ab Initio}}}} {{Quantum Dynamical Study}}},
  shorttitle = {Unraveling {{Charge}} and {{Energy Transfer}} in a {{Singlet Fission Donor}}–{{Acceptor Complex}}},
  author = {Thalmann, Karin S. and Coto, Pedro B. and Thoss, Michael},
  year = 2026,
  month = mar,
  journal = {J. Chem. Theory Comput.},
  volume = {22},
  number = {5},
  pages = {2129--2140},
  issn = {1549-9618, 1549-9626},
  doi = {10.1021/acs.jctc.5c01945},
  urldate = {2026-05-06},
  copyright = {https://creativecommons.org/licenses/by/4.0/}
}

@article{tully1990moleculara,
  title = {Molecular Dynamics with Electronic Transitions},
  author = {Tully, John C.},
  year = 1990,
  month = jul,
  journal = {J. Chem. Phys.},
  volume = {93},
  number = {2},
  pages = {1061--1071},
  issn = {0021-9606, 1089-7690},
  doi = {10.1063/1.459170},
  urldate = {2026-05-06}
}

@standard{turbomolea,
  title = {{{TURBOMOLE V7}}.5 2020, a Development of {{University}} of {{Karlsruhe}} and  {{Forschungszentrum Karlsruhe GmbH}}, 1989-2007, {{TURBOMOLE GmbH}}, since 2007; Available from {{http://www.turbomole.com.}}}
}

@article{vendrell2011multilayer,
  title = {Multilayer Multiconfiguration Time-Dependent {{Hartree}} Method: {{Implementation}} and Applications to a {{Henon}}–{{Heiles Hamiltonian}} and to Pyrazine},
  shorttitle = {Multilayer Multiconfiguration Time-Dependent {{Hartree}} Method},
  author = {Vendrell, Oriol and Meyer, Hans-Dieter},
  year = 2011,
  month = jan,
  journal = {J. Chem. Phys.},
  volume = {134},
  number = {4},
  pages = {044135},
  issn = {0021-9606, 1089-7690},
  doi = {10.1063/1.3535541},
  urldate = {2024-01-23}
}

@article{wang2003multilayer,
  title = {Multilayer Formulation of the Multiconfiguration Time-Dependent {{Hartree}} Theory},
  author = {Wang, Haobin and Thoss, Michael},
  year = 2003,
  month = jul,
  journal = {J. Chem. Phys.},
  volume = {119},
  number = {3},
  pages = {1289--1299},
  issn = {0021-9606, 1089-7690},
  doi = {10.1063/1.1580111},
  urldate = {2025-05-15}
}

@article{willems2019effect,
  title = {Effect of {{Charge-Transfer State Energy}} on {{Charge Generation Efficiency}} via {{Singlet Fission}} in {{Pentacene}}–{{Fullerene Solar Cells}}},
  author = {Willems, Robin E. M. and Meskers, Stefan C. J. and Wienk, Martijn M. and Janssen, René A. J.},
  year = 2019,
  month = apr,
  journal = {J. Phys. Chem. C},
  volume = {123},
  number = {16},
  pages = {10253--10261},
  issn = {1932-7447, 1932-7455},
  doi = {10.1021/acs.jpcc.9b00568},
  urldate = {2024-09-23},
  copyright = {http://pubs.acs.org/page/policy/authorchoice\_ccbyncnd\_termsofuse.html}
}

@standard{worthmctdh,
  title = {The {{MCTDH Package}}, {{Version}} 8.2, (2000). {{H}}.-{{D}}. {{Meyer}}, {{Version}} 8.3 (2002), {{Version}} 8.4 (2007). {{O}}. {{Vendrell}} and {{H}}.-{{D}}. {{Meyer Version}} 8.5 (2013). {{Versions}} 8.5 and 8.6 Contain the {{ML-MCTDH}} Algorithm. {{See}} {{http://mctdh.uni-hd.de}} for a Description of the {{Heidelberg MCTDH}} Package. {{Used}} Version: 8.6.4 (2023).},
  author = {Worth, G. A. and Beck, M. H. and Jäckle, A. and Meyer, H.-D.}
}

@article{xia2017singleta,
  title = {Singlet {{Fission}}: {{Progress}} and {{Prospects}} in {{Solar Cells}}},
  shorttitle = {Singlet {{Fission}}},
  author = {Xia, Jianlong and Sanders, Samuel N. and Cheng, Wei and Low, Jonathan Z. and Liu, Jinping and Campos, Luis M. and Sun, Taolei},
  year = 2017,
  month = may,
  journal = {Adv. Mater.},
  volume = {29},
  number = {20},
  pages = {1601652},
  issn = {0935-9648, 1521-4095},
  doi = {10.1002/adma.201601652},
  urldate = {2024-09-23},
  copyright = {http://onlinelibrary.wiley.com/termsAndConditions\#vor}
}

@article{zeng2016throughlinkera,
  title = {Through-{{Linker Intramolecular Singlet Fission}}: {{General Mechanism}} and {{Designing Small Chromophores}}},
  shorttitle = {Through-{{Linker Intramolecular Singlet Fission}}},
  author = {Zeng, Tao},
  year = 2016,
  month = nov,
  journal = {J. Phys. Chem. Lett.},
  volume = {7},
  number = {21},
  pages = {4405--4412},
  issn = {1948-7185, 1948-7185},
  doi = {10.1021/acs.jpclett.6b02131},
  urldate = {2024-01-19}
}

@article{zheng2016ultrafast,
  title = {Ultrafast {{Nonadiabatic Dynamics}} of {{Singlet Fission}}: {{Quantum Dynamics}} with the {{Multilayer Multiconfigurational Time-Dependent Hartree}} ({{ML-MCTDH}}) {{Method}}},
  shorttitle = {Ultrafast {{Nonadiabatic Dynamics}} of {{Singlet Fission}}},
  author = {Zheng, Jie and Xie, Yu and Jiang, Shengshi and Lan, Zhenggang},
  year = 2016,
  month = jan,
  journal = {J. Phys. Chem. C},
  volume = {120},
  number = {3},
  pages = {1375--1389},
  issn = {1932-7447, 1932-7455},
  doi = {10.1021/acs.jpcc.5b09921},
  urldate = {2024-01-19}
}

\clearpage

\begingroup
	\onecolumngrid
	\pdfbookmark[0]{Supplementary Material}{supp}
	\setcounter{section}{0}
	\setcounter{subsection}{0}
	\setcounter{equation}{0}
	\setcounter{figure}{0}
	\setcounter{table}{0}
	\setcounter{page}{1}

	\renewcommand{\theequation}{S\arabic{equation}}
	\renewcommand{\thefigure}{S\arabic{figure}}
	\renewcommand{\thetable}{S\arabic{table}}
	\renewcommand{\thepage}{S\arabic{page}}
	\renewcommand{\thesection}{S\arabic{section}}
	\renewcommand{\thesubsection}{\thesection.\arabic{subsection}}

	\begin{center}
		{\Large\bfseries Supplementary Material for: ``Mixed quantum--classical simulations of charge and energy transfer in a singlet fission--active donor--acceptor complex using anharmonic vibronic coupling models''\par}
		\vskip 0.5em
		{\normalsize Karin S. Thalmann,$^{1}$ Johan E. Runeson,$^{1}$ Pedro B. Coto,$^{2}$ and Michael Thoss$^{1}$\par}
		\vskip 0.35em
		{\small\itshape $^{1)}$Institute of Physics, University of Freiburg, Hermann-Herder-Str. 3, 79104 Freiburg, Germany.\\
		$^{2)}$Nanomaterials and Nanotechnology Research Center (CINN), CSIC-University of Oviedo-Principality of Asturias and Donostia International Physics Center (DIPC), Avda. de la Vega 4--6, 33940 El Entrego, Spain.\par}
	\end{center}
	\vskip 1.2 em
	\section{Computational details}

This section provides further information on computational details regarding the computation of the potential energy surfaces and fitting procedure, construction of the vibronic coupling models, and the quantum dynamical simulations.

\subsection{Potential energy surfaces and fit}

The linear vibronic coupling model $\mathcal{H}_\mathrm{lvc}$ was parametrized as described in Ref.~\onlinecite{thalmann2026unraveling}. The potential energy surfaces of the vibrational modes with $\omega < \SI{100}{\per\centi\meter}$ were calculated for $-0.5\leq q\leq0.5$ and the surfaces of the modes with $\omega > \SI{100}{\per\centi\meter}$ were calculated for $-0.2\leq q\leq0.2$ (step size $\Delta q=0.1$). Afterwards, the couplings were extracted using a linear fitting function.

\begin{figure}[ht]
    \begin{minipage}{0.45\linewidth}
        \includegraphics[width=\linewidth]{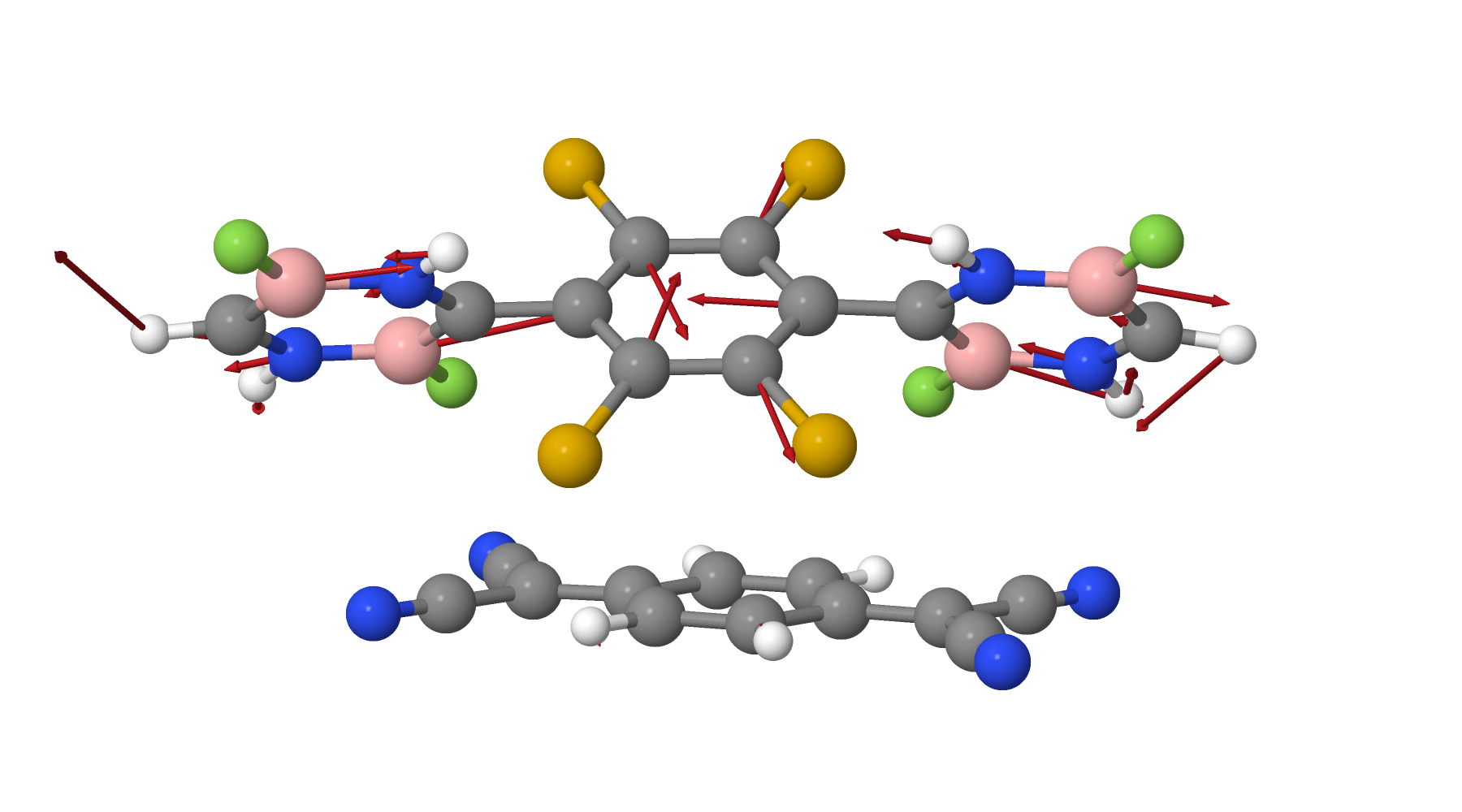}
    \end{minipage}
    \begin{minipage}{0.45\linewidth}
        \includegraphics[width=\linewidth]{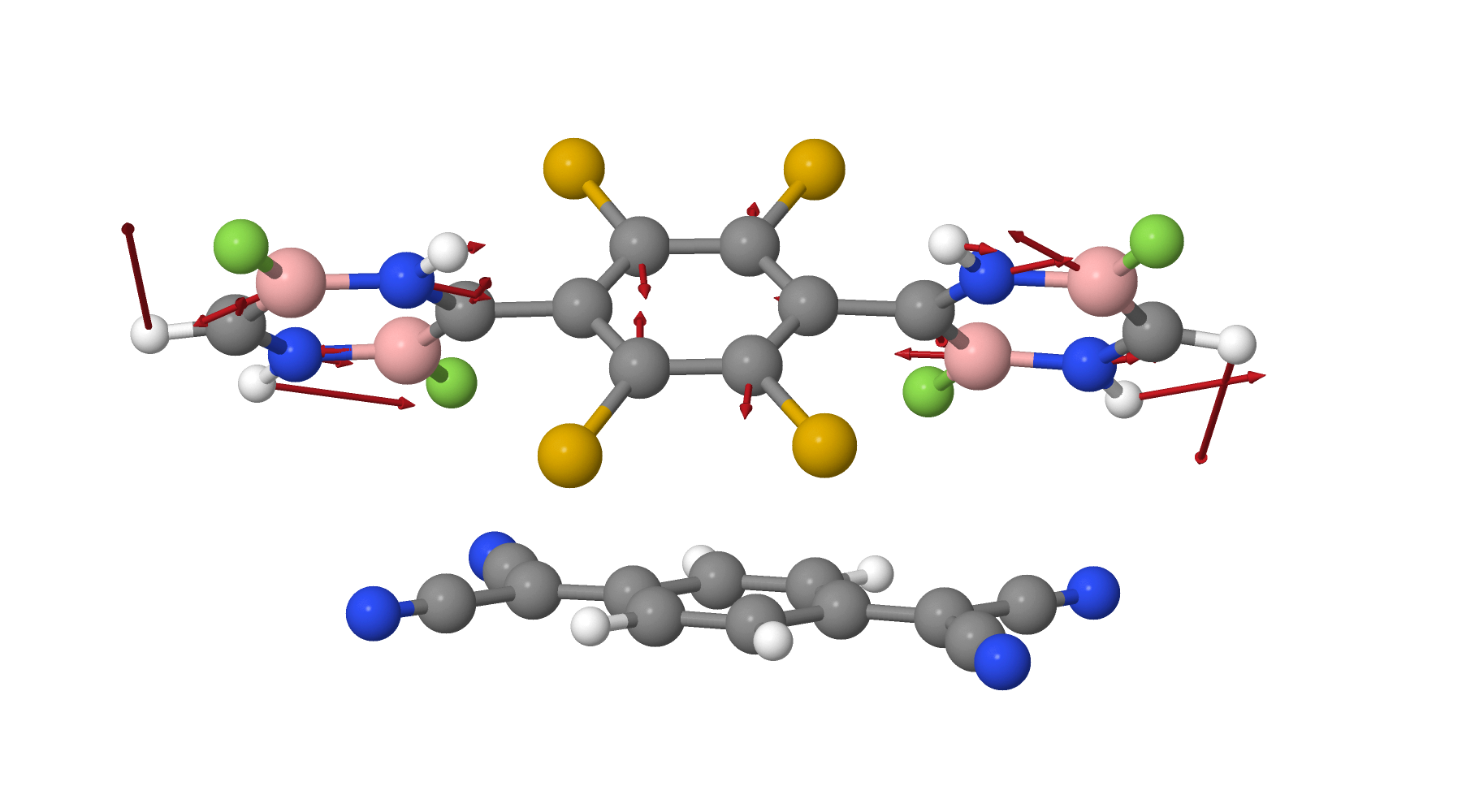}
    \end{minipage}
    \caption{Trigonal ring-breathing vibrational modes $\nu_1$ with $\omega = 1122.48$~cm$^{-1}$ (left) and $\nu_2$ with $\omega = 1179.16$~cm$^{-1}$ (right) of the tetrachlorophenylene bridge with anharmonic potential energy surfaces. The white, pink, gray, blue, green, and yellow spheres describe the H, B, C, N, F, and Cl atoms, respectively. The red arrows describe the eigenvector of the vibrational mode scaled by a factor of 15.}
    \label{fig:vibs_anh}
\end{figure}

To describe the anharmonic potential energy surfaces of the two trigonal vibrational modes $\nu_1$ and $\nu_2$ of the tetrachlorophenylene bridge of the donor--acceptor complex (see \autoref{fig:vibs_anh}), the surfaces were calculated along the vibrational modes for $-1.5\leq q\leq1.5$ (step size $\Delta q = 0.1$). Their couplings were extracted using a quartic polynomial fitting function. To achieve a close fit, constraints were set to ensure $\lambda\geq0$ for all states. An additional constraint $\gamma+\frac{1}{2}\omega\leq0$ was set for the EGGG state, while other states already fulfilled this criteria. The potential energy surfaces for selected states are presented in \autoref{fig:vibs_anh_pes}.
Finally, the coupling constants of the harmonic vibrational modes for the quadratic vibronic coupling model $\mathcal{H}_\mathrm{qvc+}$ were extracted using a quadratic fitting function with a constraint ensuring $\gamma+\frac{1}{2}\omega\geq0$.
For all models the couplings of the ground state and offdiagonal couplings were extracted using a linear fitting function.

\begin{figure}[ht]
    \centering
    \includegraphics{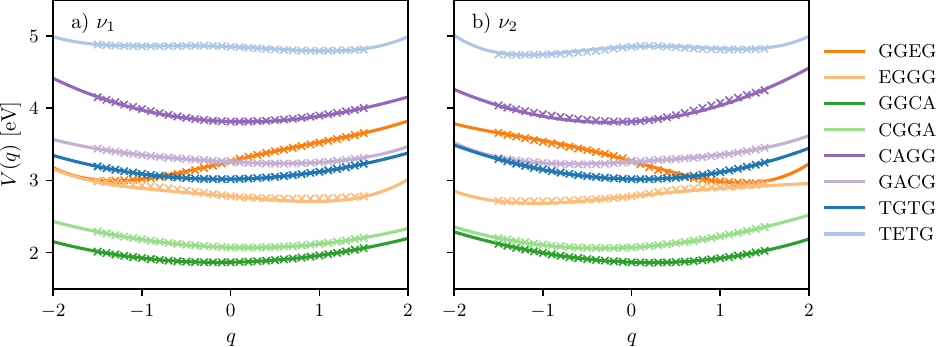}
    \caption{Potential energy surfaces of the vibrational modes $\nu_1$ and $\nu_2$ for selected states at the DFT ground state equilibrium. The crosses present the calculated values, while the lines present the fits.}    
    \label{fig:vibs_anh_pes}
\end{figure}

Since the DFT ground state equilibrium structure does not match the higher-level XMCQDPT2 ground state equilibrium structure, each model was shifted to the XMCQDPT2 equilibrium as described in the Supplementary Information of Ref.~\onlinecite{thalmann2026unraveling}. \autoref{fig:PES} in the main text shows the fitted potential energy surfaces but at the XMCQDPT2 ground state equilibrium.

\subsection{Quantum dynamical simulations}

The ML-MCTDH tree used for the dynamical simulation of the reduced model $\mathcal{H}_\mathrm{ring+}$ is presented in \autoref{fig:ML-tree}. The single particle functions and primitive basis functions were selected after carefully performed convergence tests ensuring the state populations remain largely unaffected for increasing function numbers. The vibrational modes of the calculation follow the nomenclature of Ref.~\onlinecite{thalmann2026unraveling}.

\begin{figure}[ht]
    \centering
    \includegraphics[width=0.4\linewidth]{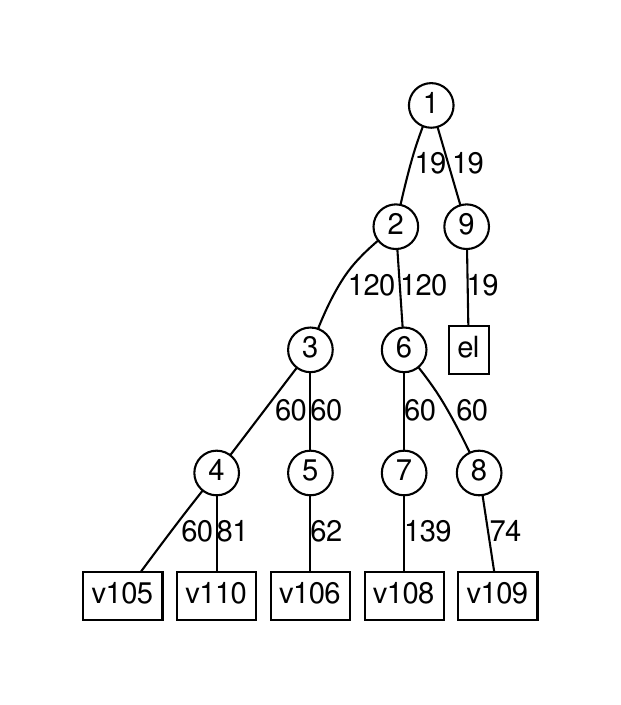}
    \caption{ML-MCTDH tree for the dynamical simulation of the reduced model $\mathcal{H}_\mathrm{ring+}$.}
    \label{fig:ML-tree}
\end{figure}

\section{Parameters of the vibronic coupling models}

The parameters of the vibronic coupling models $\mathcal{H}_\mathrm{lvc}$ (same as in Ref.~\onlinecite{thalmann2026unraveling}), $\mathcal{H}_\mathrm{lvc+}$, and $\mathcal{H}_\mathrm{qvc+}$ are provided in the files attached. The frequencies (in $\si{\per\centi\meter}$) of the 48 vibrational modes with strongest coupling are provided in \texttt{frequencies.dat}. For each model the diabatic electronic Hamiltonian with state energies and interstate couplings (in $\si{\electronvolt}$) is provided in \texttt{Vconst.dat}, the linear coupling constants in \texttt{kappa.dat}, quadratic coupling constants in \texttt{gamma.dat}, cubic coupling constants in \texttt{eta.dat}, and quartic coupling constants in \texttt{lambda.dat}. The constants (in $\si{\electronvolt}$) are provided for each vibrational mode in matrix form sorted by increasing mode frequency. The columns of the matrices present the electronic diabatic states in the following order: GGGG, GGCA, CGGA, GGGE, TGGT, EGGG, GGTT, GGEG, TGTG, EGCA, CGTA, GCGA, CAGG, GACG, GEGE, GGC$^*$A, C$^*$GGA, EGTT, and TETG.
	
	\clearpage

\endgroup

\end{document}